\documentclass[11pt,a4paper]{article}
\usepackage[T1]{fontenc}
\usepackage[utf8]{inputenc}
\usepackage{lmodern,microtype}
\usepackage[margin=22mm,headheight=14pt]{geometry}
\usepackage{amsmath,amssymb,amsthm,mathtools,bm}
\usepackage{booktabs,tabularx,array}
\usepackage{graphicx,xcolor,tikz,pgfplots}
\usetikzlibrary{arrows.meta,positioning,calc,shapes.geometric,fit}
\pgfplotsset{compat=1.18, every axis/.append style={tick label style={font=\small}, label style={font=\small},legend style={font=\small,draw=none,fill=white},axis line style={line width=.45pt},grid style={gray!20}}}
\usepackage[font=small,labelfont=bf]{caption}
\usepackage{hyperref,fancyhdr,enumitem,listings,placeins}
\hypersetup{colorlinks=true,linkcolor=blue!45!black,citecolor=blue!45!black,urlcolor=blue!45!black,pdftitle={Two-Photon Communication and Mediated Parity Agreement with Remote Optical Couplers}}
\definecolor{navy}{HTML}{12304A}\definecolor{teal}{HTML}{087E86}\definecolor{violet}{HTML}{7654A2}\definecolor{gold}{HTML}{BF8733}
\setlist[itemize]{topsep=2pt,itemsep=1pt,leftmargin=*}
\newtheorem{proposition}{Proposition}

\newcommand{\ket}[1]{\lvert #1\rangle}
\newcommand{\bra}[1]{\langle #1\rvert}

\newcommand{\ee}{\mathrm e}
\title{Two-Photon Communication and Mediated Parity Agreement with Remote Optical Couplers}
\author{Luis Adri\'an Lizama-P\'erez\\\small Universidad Aut\'onoma Metropolitana, Unidad Lerma, Mexico\\\small\href{mailto:l.lizama@ler.uam.mx}{\texttt{l.lizama@ler.uam.mx}}}
\date{1 December 2026}
\begin{document}\maketitle
\begin{abstract}
A reader sends one photon into each input of a remotely controlled two-port coupler and measures both returning modes. Selecting complete reflection or balanced mixing encodes one classical bit in the split or bunched occupation of the outgoing pair. We derive the counting channel, quantify the effects of distinguishability, switching errors and losses, and compare its information rate with a fixed-energy coherent probe. For two remote users, Alice instead randomizes the input between a split pair and a coherent bunched pair and keeps its binary label private. Each remote coupler adds its user's bit to the optical label modulo two. Subtracting the preparation label from the measured label yields the users' parity. In an aligned ideal cascade, the users agree on a uniform bit, and the intermediate two-mode field is maximally mixed on the logical subspace even given the public parity. We specify the separate endpoint and intermediate views for which privacy holds and derive the parity error caused by differential phase drift.
\end{abstract}

\section{Introduction}
We study two uses of a reader-supplied photon pair. In the first, one remote user encodes a classical bit in the setting of a passive optical coupler. In the second, two users choose settings in sequence and the reader announces one public bit. In both arrangements the reader supplies the light and the detectors. Each remote user supplies the electrical or mechanical control of a coupler.

The physical starting point is Hong--Ou--Mandel (HOM) interference \cite{hong,bouchard}, which distinguishes two-photon output occupations through interference of indistinguishable amplitudes. In quantum reading, information is recovered by discriminating optical transformations under a resource constraint \cite{pirandola,nair,dallarno,unitary,ortolano}. More general treatments allow adaptive interrogation and optimize over reading strategies \cite{daswilde,pirandolalimits}. The present setting shares this probe--device geometry but replaces a stored memory symbol with a dynamically selected communication symbol. Its objective is a specified classical input--output channel rather than the unrestricted reading capacity.

Centralized optical preparation and detection also have precedents in plug-and-play quantum cryptography \cite{muller}, deterministic two-way communication \cite{lm05}, semiquantum protocols \cite{boyer,boyergelles}, and passive-user Loop-Back schemes \cite{lb,rot}. Their security objectives and allowed remote operations differ. A second relevant research direction is quantum private comparison, in which a mediator determines equality without learning the inputs under a prescribed trust model; recent examples employ rotational encryption of single photons \cite{hou} or restricted participants and Bell states \cite{sqpc}. The present construction instead encodes binary parity in the occupation of a common two-photon field passing through two configurable couplers. Its privacy statement is restricted to explicitly identified observations, not an adversarial private-comparison security theorem.

The contributions are threefold. First, we derive an explicit counting channel for a remotely selected unitary, including distinguishability, switching errors, loss and detector noise, and relate the resulting classical capacity \cite{shannon} to a specified coherent-state benchmark. Second, we identify the two-photon logical subspace on which sequential coupler settings compose as binary additions, enabling parity recovery through a private preparation label. Third, we distinguish endpoint and intermediate observations, quantify differential phase sensitivity, and connect the optical model to measurable round-trip and energy budgets. Neither deterministic unitary discrimination nor private comparison itself is claimed as novel; the contribution lies in their specific physical and information-theoretic integration in a reader-supplied optical architecture.

\section{Two-photon communication}
\begin{figure}[!htbp]
\centering
\begin{tikzpicture}[>=Latex,font=\small,scale=1.08, every node/.style={transform shape}]
\node[draw=teal,rounded corners,fill=teal!7,minimum width=2.2cm,minimum height=.75cm] (s1) at (0,1.6) {Alice: source 1 $\ket1$};
\node[draw=teal,rounded corners,fill=teal!7,minimum width=2.2cm,minimum height=.75cm] (s2) at (8,1.6) {Alice: source 2 $\ket1$};
\node[draw=violet,rounded corners,fill=violet!10,minimum width=2.35cm,minimum height=1.1cm,align=center] (x) at (4,0.8) {Coupler $X(T_b)$\\ Bob sets $T_b$};
\node[draw=navy,rounded corners,fill=navy!7,minimum width=2.3cm,minimum height=.75cm] (d1) at (0,-1.1) {Alice: detector $D_1$};
\node[draw=navy,rounded corners,fill=navy!7,minimum width=2.3cm,minimum height=.75cm] (d2) at (8,-1.1) {Alice: detector $D_2$};
\draw[->,thick] (s1.south east) -- (x.north west) node[pos=.45,above,sloped] {$a^\dagger$};
\draw[->,thick] (s2.south west) -- (x.north east) node[pos=.45,above,sloped] {$b^\dagger$};
\draw[->,thick] (x.south west) -- (d1.north east) node[pos=.42,below,sloped] {$n_1$};
\draw[->,thick] (x.south east) -- (d2.north west) node[pos=.42,below,sloped] {$n_2$};
\end{tikzpicture}
\caption{Single-user architecture. Alice supplies both photons and counts both outputs. Bob controls the optical transformation but neither injects photons nor measures them. Physical input/output routing may involve fibres; optical losses are represented separately.}
\label{fig:setup}
\end{figure}
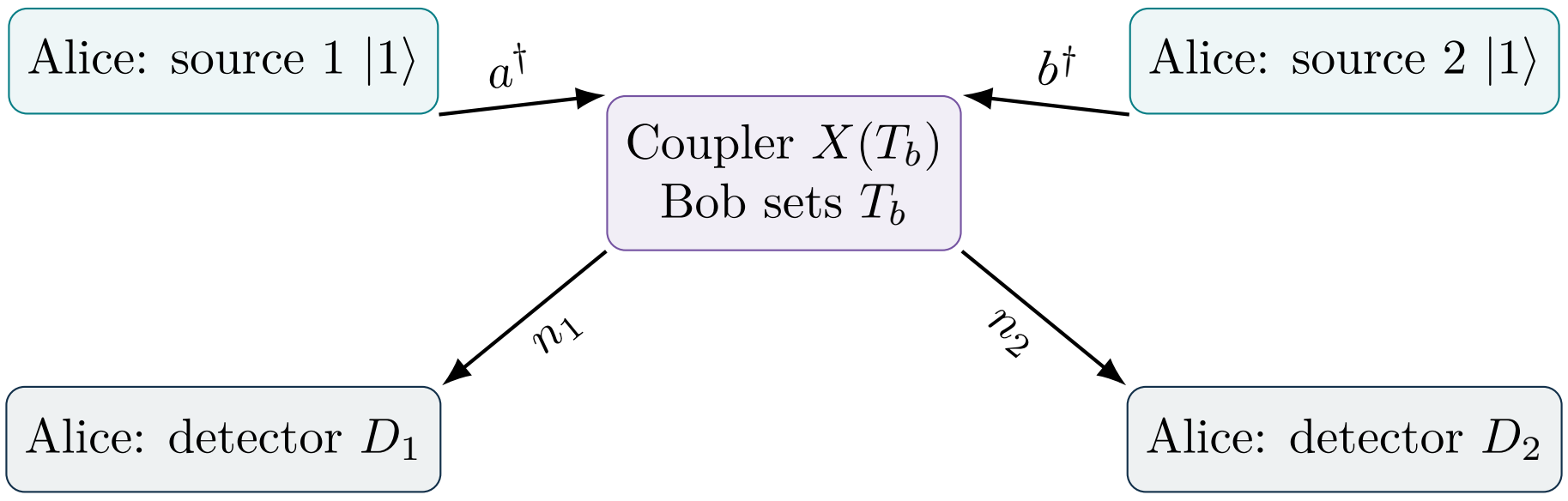
\begin{table}[!htbp]\centering\small
\caption{Model parameters and operational definitions.}\label{tab:params}
\begin{tabularx}{\linewidth}{@{}lXl@{}}\toprule
Symbol & Definition & Range / units\\\midrule
$b$ & Bob's intended binary symbol & $\{0,1\}$\\
$T_b$ & Optical intensity transmissivity for intended symbol $b$ & $[0,1]$\\
$V$ & HOM mode-overlap visibility, $\lvert\langle\phi_1\vert\phi_2\rangle\rvert^2$ & $[0,1]$\\
$q_b$ & Two-photon bunching probability at an ideal coupler & $[0,1]$\\
$\eta$ & Per-photon total transmission and detection probability & $[0,1]$\\
$s$ & Probability that Bob's switch selects the other setting & $[0,1]$\\
$\lambda$ & Mean dark counts per detector per detection window & counts/window\\
$g$ & Probability that a prepared pair is available per clock cycle & $[0,1]$\\
$E$ & Mean incident photon number in a coherent probe & photons/use\\
$R_Q$ & Achievable information with the specified Fock/count receiver & bits/use\\
$\chi_{\rm coh}$ & Holevo information of a specified coherent-state ensemble & bits/use\\
$\varepsilon$ & Target communication error probability & $[0,1]$\\
$L$ & Alice--Bob one-way fibre length & km\\
$\alpha$ & Fibre power attenuation coefficient & dB/km\\
$\tau_{\rm in},\tau_{\rm out}$ & Per-mode forward and return transmission & $[0,1]$\\
$\kappa$ & Coherent mode-mixing / cross-talk amplitude & $[0,1]$\\\bottomrule
\end{tabularx}
\end{table}
\begin{table}[!htbp]\centering\small
\caption{Acronyms and distinctions.}\label{tab:acronym}
\begin{tabularx}{\linewidth}{@{}lX@{}}\toprule
HOM & Hong--Ou--Mandel two-photon interference\\
PNR & Photon-number-resolving detection\\
POVM & Positive-operator-valued measure\\
BER & Bit error rate (single-symbol hard decision)\\
BEC & Binary erasure channel\\
BS & Beam splitter / two-port coupler\\
QRI & Quantum reading / interrogation of an optical device\\
LB-QKD & Loop-Back quantum key distribution\\
MZI & Mach--Zehnder interferometer (possible coupler implementation)\\
SMP & Simultaneous-message-passing communication model\\
Holevo $\chi$ & Upper bound to accessible information for a classical--quantum ensemble; not generally an individual-measurement rate\\\bottomrule
\end{tabularx}
\end{table}

Choose the two-port unitary convention
\begin{equation}\label{eq:U}
U(T)=\begin{pmatrix}\sqrt T&i\sqrt{1-T}\\i\sqrt{1-T}&\sqrt T\end{pmatrix},\qquad 0\le T\le1.
\end{equation}
The incident two-photon state is $\ket{1,1}_{ab}=a^\dagger b^\dagger\ket{0,0}$. The transformation of creation operators through \eqref{eq:U}, including the bosonic factor $\sqrt{2!}$, yields up to an overall phase
\begin{equation}\label{eq:state}
\ket{\Psi_T}=(2T-1)\ket{1,1}+i\sqrt{2T(1-T)}\bigl(\ket{2,0}+\ket{0,2}\bigr).
\end{equation}
The normalization is $(2T-1)^2+4T(1-T)=1$. The corresponding ideal probabilities are
\begin{align}\label{eq:idealcount}
P(1,1\mid T,V=1)&=(2T-1)^2,\\
P(2,0\mid T,V=1)&=P(0,2\mid T,V=1)=2T(1-T).
\end{align}
Let the two photons have normalized internal wave packets $\ket{\phi_1},\ket{\phi_2}$ with $V=|\langle\phi_1|\phi_2\rangle|^2$. When the detectors do not resolve the internal modes, the count distribution becomes
\begin{equation}\label{eq:q}
q(T,V)=2(1+V)T(1-T),\qquad
P(1,1)=1-q,\quad P(2,0)=P(0,2)=\frac q2.
\end{equation}
This is the central statistic of the proposed \emph{counting} receiver. The general relative optical phase of the physical coupler matters to coherent benchmarking; transmissivity alone does not completely specify an optical unitary.

\begin{proposition}[Optimal contrast for the prescribed probe and receiver]
For a fixed visibility $V$, the maximum total-variation distance between the outcome distributions of any two transmissivities $T_0,T_1\in[0,1]$ equals $(1+V)/2$, and is attained by $(T_0,T_1)=(0,1/2)$ or $(1,1/2)$.
\end{proposition}
\begin{proof}
The three outcomes have distributions $(1-q,q/2,q/2)$. Their total-variation distance is $|q(T_1,V)-q(T_0,V)|$. By \eqref{eq:q}, $q$ ranges from $0$ at $T\in\{0,1\}$ to $(1+V)/2$ at $T=1/2$. The stated pair realizes the full range.
\end{proof}
We henceforth choose
\begin{equation}\label{eq:bits} b=0:\ T_0=0;\qquad b=1:\ T_1=\tfrac12.\end{equation}
At $V=1$, the two outgoing vectors are $\ket{1,1}$ and $i(\ket{2,0}+\ket{0,2})/\sqrt2$, which have zero inner product. Counting the total output occupation distinguishes them perfectly in one optical use.

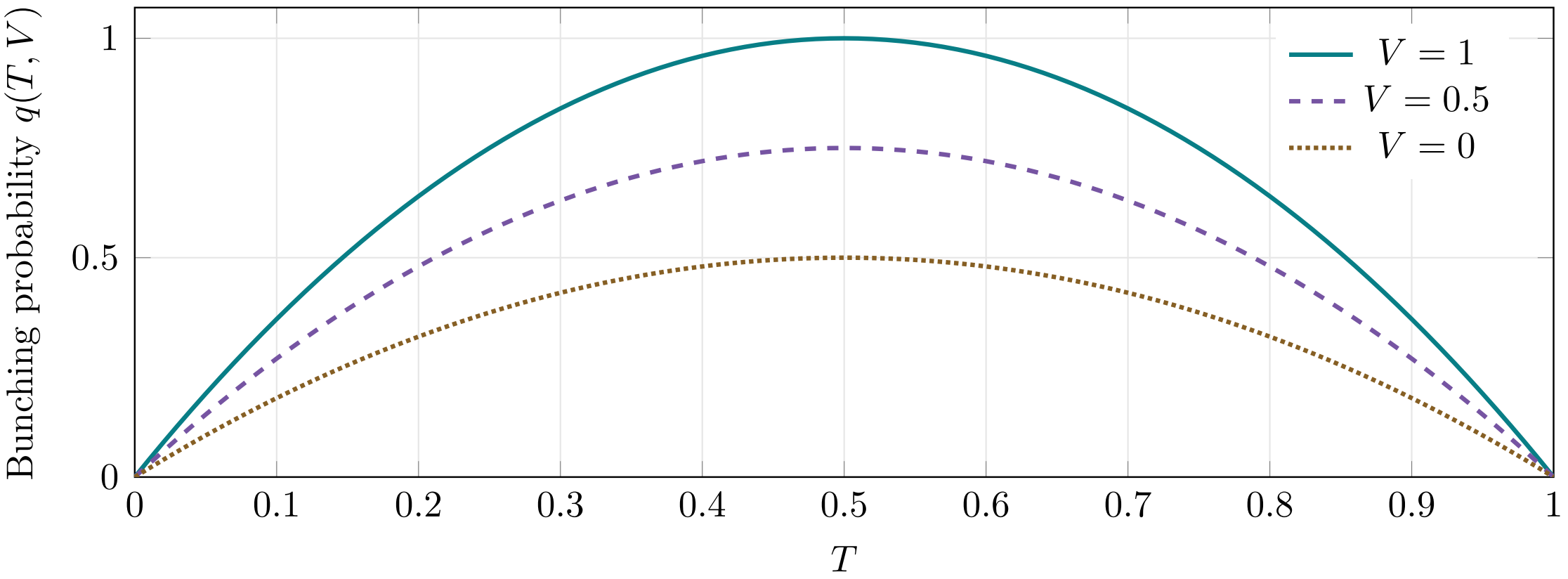
\begin{figure}[!htbp]\centering
\begin{tikzpicture}
\begin{axis}[width=.90\linewidth,height=6cm,xlabel={$T$},ylabel={Bunching probability $q(T,V)$},xmin=0,xmax=1,ymin=0,ymax=1.07,grid=major,legend pos=north east,legend style={font=\small,fill=white},line width=1.2pt]
\addplot[teal,domain=0:1,samples=101]{4*x*(1-x)};\addlegendentry{$V=1$}
\addplot[violet,domain=0:1,samples=101,dashed]{3*x*(1-x)};\addlegendentry{$V=0.5$}
\addplot[gold!70!black,domain=0:1,samples=101,densely dotted]{2*x*(1-x)};\addlegendentry{$V=0$}
\end{axis}\end{tikzpicture}
\caption{The prescribed probe/receiver achieves maximum contrast by switching between an extreme transmissivity and the balanced coupler.}
\label{fig:q}
\end{figure}

\begin{figure}[!htbp]
\centering
\begin{tikzpicture}[>=Latex,thick,font=\small,scale=1.08]
\node[draw=teal,fill=teal!6,rounded corners,minimum width=3.0cm,minimum height=.75cm] (a) at (-3.0,1.10) {$b=0:\ T=0$};
\node[draw=violet,fill=violet!7,rounded corners,minimum width=3.0cm,minimum height=.75cm] (b) at (3.0,1.10) {$b=1:\ T=1/2$};
\node[draw,rounded corners,minimum width=3.1cm,minimum height=.85cm] (c) at (-3.0,-.55) {$(n_1,n_2)=(1,1)$};
\node[draw,rounded corners,minimum width=3.9cm,minimum height=.85cm,align=center] (d) at (3.0,-.55) {$(2,0)$ or $(0,2)$\\each with probability $1/2$};
\draw[->,teal] (a)--(c) node[midway,left] {$100\%$};
\draw[->,violet] (b)--(d) node[midway,right] {HOM};
\node[teal,align=center,text width=4cm] at (-3.0,-1.40) {Alice decodes $\hat b=0$};
\node[violet,align=center,text width=4cm] at (3.0,-1.40) {Alice decodes $\hat b=1$};
\end{tikzpicture}
\caption{One-use input--output mapping for the two settings. The device setting carries Bob's symbol; the photon-number record determines Alice's decision.}
\label{fig:logic}
\end{figure}
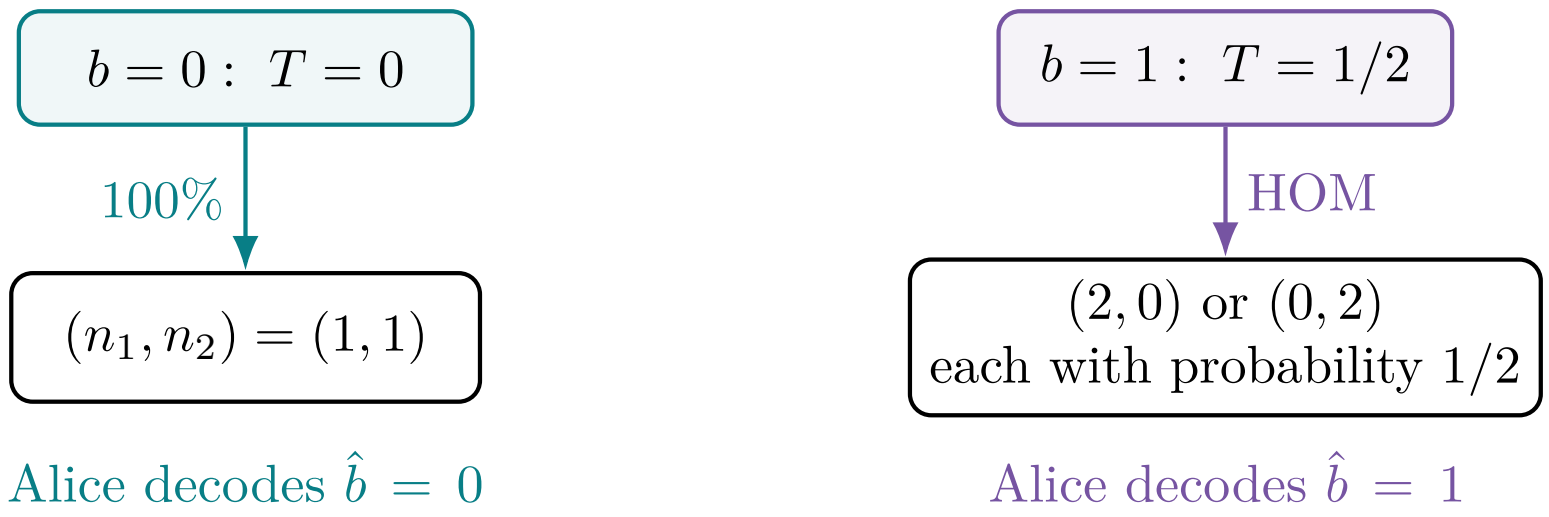

The receiver returns $Y=0$ for $(n_1,n_2)=(1,1)$ and $Y=1$ for either bunched event. With ideal settings \eqref{eq:bits}, its transition matrix (rows $b=0,1$; columns $Y=0,1$) is
\begin{equation}\label{eq:matrix}
W_V=\begin{pmatrix}1&0\\(1-V)/2&(1+V)/2\end{pmatrix}.
\end{equation}
The channel has asymmetric error, with $P_e=(1-V)/4$ for equiprobable bits. Write $p=(1+V)/2$ and $H_2(u)=-u\log_2 u-(1-u)\log_2(1-u)$. For $P(B=1)=u$,
\begin{equation}\label{eq:mi}
I(B;Y)=H_2(up)-uH_2(p).
\end{equation}
Maximizing over $u$ gives the binary asymmetric-channel capacity
\begin{equation}\label{eq:capacity}
C(V)=\log_2\left[1+2^{-H_2(p)/p}\right].
\end{equation}
Thus $C(1)=1$ bit/use, whereas $C(0)=\log_2(5/4)\simeq0.32193$ bits/use. Capacity describes asymptotically coded transmissions over repeated independent symbols. It is \emph{not} the success probability of decoding a single unknown bit in one experiment.

\textbf{Example 1 (one ideal interrogation).} Bob sets $b=0$, Alice measures $(1,1)$ deterministically. For $b=1$ she obtains $(2,0)$ or $(0,2)$ with probability $1/2$ each. Each pattern unambiguously identifies Bob's choice; neither Bob's emitted light nor an additional acknowledgment is required.

\textbf{Example 2 (imperfect overlap).} With $V=0.90$, setting $b=1$ produces $(1,1)$ with probability $0.05$, and the two bunched patterns with probability $0.475$ each. The bit-one error is $5\%$; averaging equiprobable bits gives BER $2.5\%$. Error correction over a sequence of individually interrogated symbols is possible without introducing a second device use per symbol.

\textbf{Example 3 (calibration errors).} Put $T_0=\delta$ and $T_1=1/2+\epsilon$. For $q_1\ge q_0$ and equal bit priors, the minimum hard-decision error is
\begin{equation}\label{eq:calib}
P_e=\frac{1-q_1+q_0}{2},\quad q_0=2(1+V)\delta(1-\delta),\quad q_1=2(1+V)(1/4-\epsilon^2).
\end{equation}
The balanced setting degrades quadratically in $\epsilon$, while the near-zero setting degrades to first order in $\delta$. This supplies a clear calibration priority.

\section{Mediated parity agreement}\label{sec:two}
The single-user experiment uses a fixed split pair: observing the return is how Alice reads Bob's bit. With two users the objective changes. Alice should read their parity, and the field between their couplers should conceal the first user's choice. With the same fixed input, the first device already writes that choice into perfectly distinguishable occupations. We therefore change the preparation and the classical decoding for the two-user experiment.

Use two orthogonal states of the same two photons,
\[
 |S\rangle=|1,1\rangle,\qquad |J\rangle=(|2,0\rangle+|0,2\rangle)/\sqrt2,
 \qquad |L_0\rangle=|S\rangle,\quad |L_1\rangle=|J\rangle .
\]
For each pair Alice privately samples a fresh uniform bit $r$ and prepares $|L_r\rangle$. Starting with $|S\rangle$, a calibrated switchable coupler can prepare either state: complete reflection preserves $S$ and balanced mixing produces $J$ up to phase. The bunched input must be a coherent superposition. A classical mixture of its two occupations would fail to reverse the interference at a later balanced coupler.

\begin{figure}[htbp]\centering
\begin{tikzpicture}[>=Latex,font=\small,
 box/.style={draw,rounded corners,align=center,minimum height=1.05cm,minimum width=3.35cm,inner sep=4pt},
 light/.style={->,draw=teal!78!black,thick},
 msg/.style={->,draw=navy,dashed,thick}]
\draw[rounded corners,draw=teal!70!black,fill=teal!3] (-2.2,-3.18) rectangle (2.2,2.03);
\node[font=\bfseries] at (0,1.72) {Alice};
\node[box,fill=white] (src) at (0,.88) {Pair source + coupler\\prepare $|L_r\rangle$};
\node[box,fill=white] (rx) at (0,-1.05) {Two number detectors\\record raw label $y$};
\node[box,fill=white] (dec) at (0,-2.53) {Classical decoding\\$p=y\oplus r$};
\draw[->,gray] (rx.south)--(dec.north);
\draw[->,gray] (src.west)--++(-.31,0) |- (dec.west);
\node[fill=teal!3,inner sep=1pt] at (-1.98,-.13) {$r$};
\node[box,fill=violet!8] (b) at (9.15,.88) {$\boldsymbol{B_1}$\\coupler $X(T_{b_1})$};
\node[box,fill=violet!8] (c) at (9.15,-1.05) {$\boldsymbol{B_2}$\\coupler $X(T_{b_2})$};
\foreach \offset in {-1.7mm,1.7mm}{
 \draw[light] ([yshift=\offset]src.east)--([yshift=\offset]b.west);
 \draw[light] ([xshift=\offset]b.south)--([xshift=\offset]c.north);
 \draw[light] ([yshift=\offset]c.west)--([yshift=\offset]rx.east);}
\node[above] at (4.8,1.10) {Launch $|L_r\rangle$};
\node[anchor=east] at (8.80,-.085) {Intermediate $|L_{r\oplus b_1}\rangle$};
\node[below] at (4.8,-1.28) {Return $|L_y\rangle$, $y=r\oplus b_1\oplus b_2$};
\draw[msg] (dec.east)--(9.15,-2.53)--(c.south);
\draw[msg] (9.15,-2.53)--(11.12,-2.53) |- (b.east);
\node[above,navy] at (5.30,-2.51) {Public parity $p$};
\end{tikzpicture}
\caption{Physical arrangement for $A\to B_1\to B_2\to A$. The paired solid arrows are two optical modes carrying one photon pair through both couplers. Alice retains the classical preparation bit $r$ locally. The dashed arrows carry the authenticated announcement to both users. For $r=1$, $b_1=1$, $b_2=0$, follow the three optical spans clockwise: Alice launches $J$, $B_1$ changes it to $S$, and $B_2$ returns $S$. Alice reads $y=0$ and announces $p=1$.}\label{fig:two-route}
\end{figure}
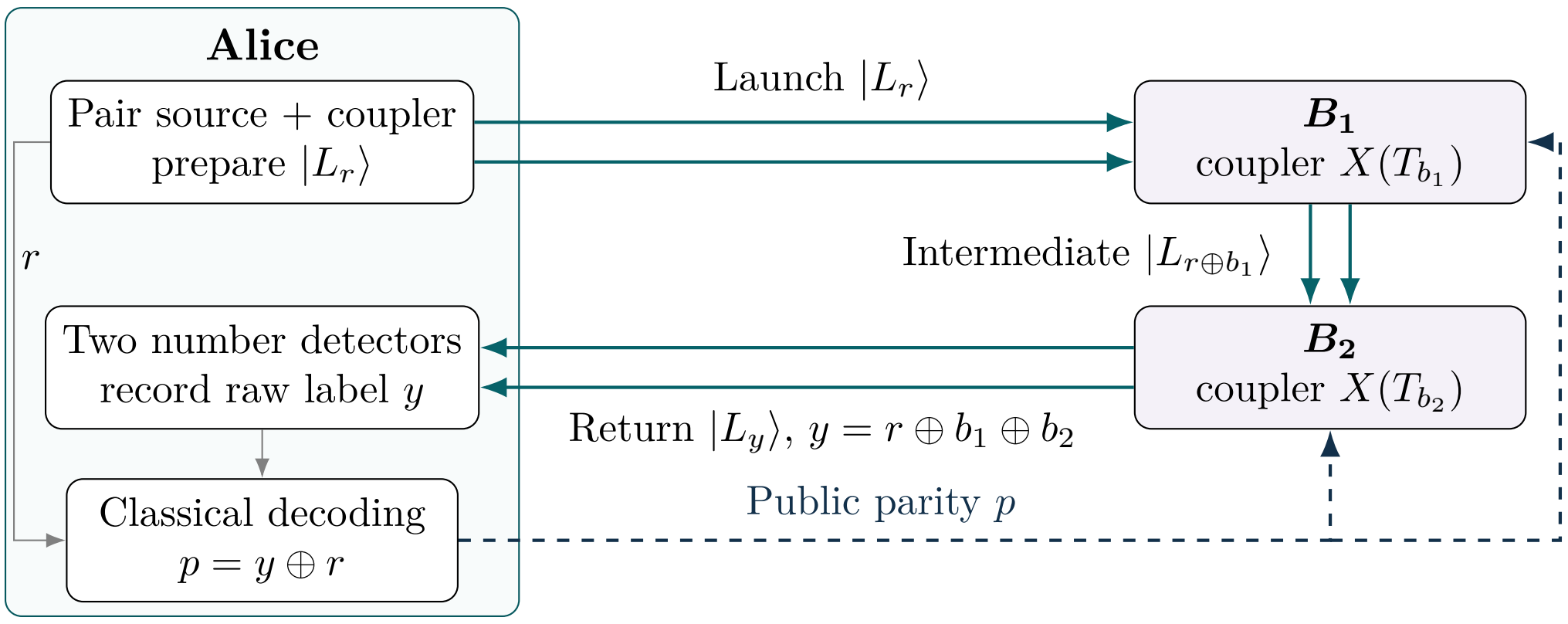

Figure~\ref{fig:two-route} shows the physical layout. Starting at the source in Alice\textquoteright s station, follow both optical modes clockwise through $B_1$ and $B_2$ and back to the detectors at Alice. Each user independently draws a uniform private bit $b_i$ and selects $T_0=0$ or $T_1=1/2$. For the convention in Eq.~\eqref{eq:U}, the mode transformation is $U_\theta=\cos\theta\,I+i\sin\theta\,X$ with $T=\cos^2\theta$. Its two-photon representation on $(S,J)$ is $\cos(2\theta)I+i\sin(2\theta)X_L$, where $X_L$ interchanges $S$ and $J$. Hence complete reflection acts as $-I$ and balanced mixing as $iX_L$. Each user XORs its bit into the occupation label, up to a global phase.

Alice records $y=0$ for $(1,1)$ and $y=1$ for $(2,0)$ or $(0,2)$. Fewer than two counts give an erasure. For a valid ideal trial,
\[
 z=r\oplus b_1,\quad y=z\oplus b_2,\quad
 p=y\oplus r=b_1\oplus b_2,\qquad K_1=b_1,\quad K_2=p\oplus b_2 .
\]
Only $p$ is announced on an authenticated channel. For example, $r=1$, $b_1=1$, $b_2=0$ gives the optical sequence $J,S,S$. Alice observes a split, corrects by $r=1$, and announces odd parity. Thus $B_2$ recovers $1$.

\begin{table}[htbp]\centering
\caption{All user settings. Each entry under a source label gives the intermediate and returned states, in that order. Global phases are omitted.}\label{tab:two}
\begin{tabular}{cccccc}\toprule
$b_1$ & $b_2$ & $r=0$ & $r=1$ & announced $p$ & shared $K$\\\midrule
0&0&$S,S$&$J,J$&0&0\\
0&1&$S,J$&$J,S$&1&0\\
1&0&$J,J$&$S,S$&1&1\\
1&1&$J,S$&$S,J$&0&1\\\bottomrule
\end{tabular}\end{table}

\begin{proposition}
In an ideal accepted trial, the corrected RFR-X announcement and the one-position angular word for two users determine the same binary relation.
\end{proposition}
\begin{proof}
In the angular test each user applies a polarization rotation $s_i\pi/4$, with $s_i=(-1)^{b_i}$, about a common axis. The total angle is $\Theta=(s_1+s_2)\pi/4$. The probability of the outcome $C$ complementary to the prepared reference is $\sin^2\Theta$. Equal bits give $\Theta=\pm\pi/2$ and hence $C$ with certainty. Unequal bits give $\Theta=0$ and hence the reference outcome $N$ with certainty. In Table~\ref{tab:two}, these same two input classes give corrected announcements $p=0$ and $p=1$, respectively. Thus $C\leftrightarrow p=0$ and $N\leftrightarrow p=1$ for either private preparation label.
\end{proof}
The equivalence concerns the decoded output. Privacy depends on the optical state accessible on each span and is examined below.

For four users, composing the same two RFR-X settings gives $p=b_1\oplus b_2\oplus b_3\oplus b_4$. Both $0000$ and $0011$ yield $p=0$. The four-user angular word uses two trials with magnitudes $\pi/8$ and $\pi/4$. The first input gives total angles $\pi/2$ and $\pi$, hence the signature $(C,N)$. For the second input the signs cancel in both trials, giving $(N,N)$. This example identifies the additional discrimination supplied by the angular word.

\begin{proposition}
Assume ideal aligned couplers, the prescribed source, independent uniform $r,b_1,b_2$, and honest counting and announcement. The users agree on a uniform bit. Both (i) Alice's endpoint view and (ii) the intermediate field together with the public parity, considered separately, are independent of that bit.
\end{proposition}
\begin{proof}
Correctness follows from $K_2=(b_1\oplus b_2)\oplus b_2=b_1$. Conditional on either $K=k$, the registers $(r,p)$ are independent fair bits, and the returned state is $|L_{r\oplus p}\rangle$. Hence Alice's joint preparation record, return and announcement have the same distribution and conditional optical states for both values of $k$, including any subsequent count of the occupied port.

For the intermediate observer let $Q$ denote both traveling modes. Conditional on $K=k$ and $p$, the independent secret $r$ still randomizes $z=r\oplus k$. Consequently
\[
 \rho_{Q\mid K=k,P=p}=\tfrac12\bigl(|S\rangle\langle S|+|J\rangle\langle J|\bigr)
 = I_{\{S,J\}}/2 .
\]
The public parity is itself uniform given $k$. The optimal guessing probability from either specified view is therefore $1/2$.
\end{proof}
The same conditional argument applies to accepted trials for mode-, bit- and mask-independent loss with negligible dark counts and inaccessible loss environments. Experimental acceptance should be checked separately for all eight triples.

The source-to-$B_1$ interface must be protected against joint observation with the intermediate span. Their labels are $r$ and $z$, which together determine $K=r\oplus z$. Likewise, the intermediate and return labels together yield $b_2=z\oplus y$, which determines $K$ once $p$ is announced. Access to the intermediate label together with Alice's private record also reveals $K$. A biased mask with $\Pr(r=0)=a$ permits intermediate guessing with probability $\max(a,1-a)$; reusing a mask across rounds reveals relations between successive key bits. The optical paths used to prepare $S$ and $J$ must match in timing, spectrum and other degrees of freedom that might carry a copy of $r$.

The proof describes the specified views in an honest execution. It supplies no authentication mechanism, integrity guarantee against replacement of the field, or composable key rate on an open channel. Source enforcement matters even at the endpoint: for an unauthorized input $|2,0\rangle$, user settings $00$ and $11$ return distinct occupations $|2,0\rangle$ and $|0,2\rangle$ up to phase. Fixing the total photon number alone cannot enforce the preparation.

Let a differential phase $D=\mathrm{diag}(1,e^{i\delta})$ act between the users. A split state acquires a global phase. For a bunched input the phase produces symmetric and antisymmetric components with weights $\cos^2\delta$ and $\sin^2\delta$. The second balanced coupler converts only the symmetric component to a split state. Thus a wrong declaration requires $z=r\oplus b_1=1$ and $b_2=1$. Its conditional probability for those settings is $\sin^2\delta$, giving
\begin{equation}
 \Pr(K_1\ne K_2\mid r,b_1,b_2)=\mathbf{1}_{\{r\oplus b_1=1,\ b_2=1\}}\sin^2\delta,
 \qquad \Pr(K_1\ne K_2)=\tfrac14\sin^2\delta .
 \label{eq:two-phase}
\end{equation}
For $r=0$ the affected user setting is $11$; for $r=1$ it is $01$. In the former case an even declaration becomes odd; in the latter an odd declaration becomes even. Averaging gives a fair public bit but $\Pr(K=1\mid p=1)=1/2+\sin^2\delta/4$. At $\delta=\pi/6$ the disagreement rate is $1/16$ and that posterior is $9/16$. Checking only the frequency of odd announcements would miss the bias.

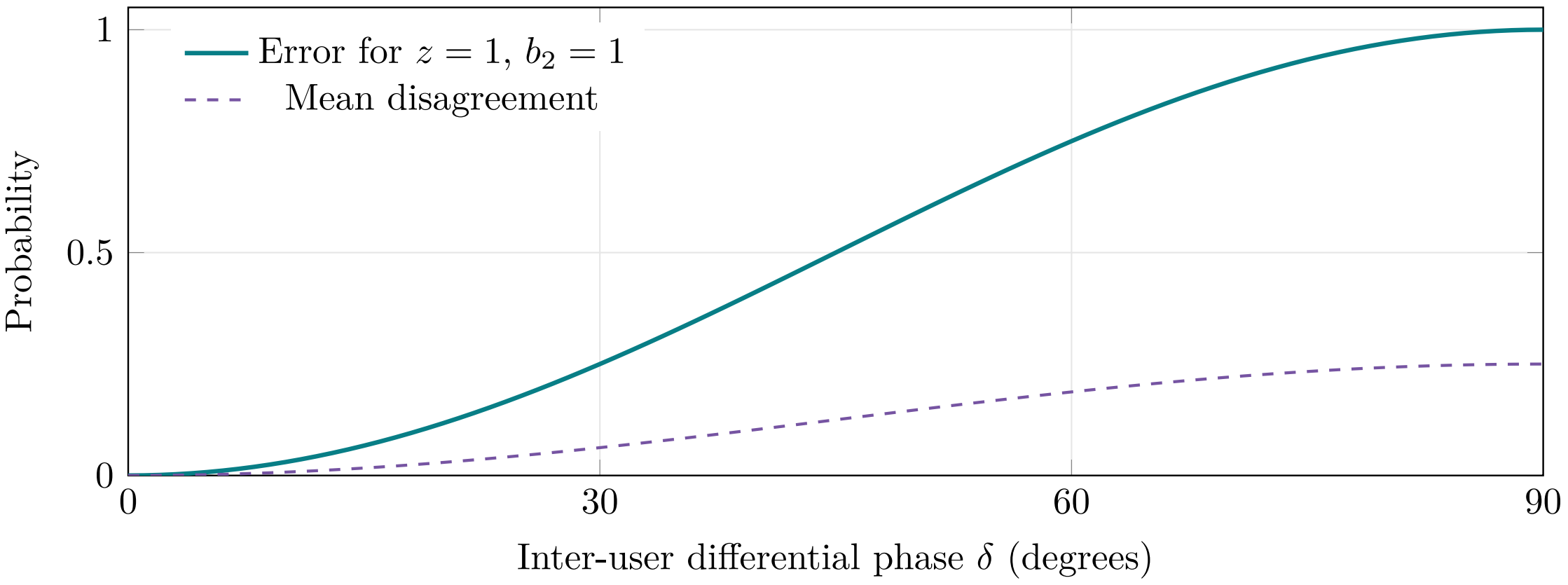
\begin{figure}[htbp]\centering
\begin{tikzpicture}
\begin{axis}[width=.90\linewidth,height=6cm,xmin=0,xmax=90,ymin=0,ymax=1.05,xtick={0,30,60,90},xlabel={Inter-user differential phase $\delta$ (degrees)},ylabel={Probability},grid=major,legend pos=north west]
\addplot[teal,very thick,domain=0:90,samples=91]{sin(x)^2};\addlegendentry{Error for $z=1$, $b_2=1$}
\addplot[violet,thick,dashed,domain=0:90,samples=91]{sin(x)^2/4};\addlegendentry{Mean disagreement}
\end{axis}\end{tikzpicture}
\caption{Phase sweep with a fresh source label. Two of the eight input triples contribute to the upper curve. Separate their count histograms when testing the source and phase alignment.}\label{fig:two-phase}
\end{figure}
\FloatBarrier

\section{Channel performance and optical energy}
We use a precisely defined classical-optical family: arbitrary two-mode coherent probes $\ket{\alpha_1,\alpha_2}$ with $\|\bm\alpha\|^2=E$ and full coherent access to both output modes. The coupler is the phase-sensitive unitary \eqref{eq:U}, with no unknown global output phases. A phase-randomized or phase-reference-free benchmark is a different operational problem.

For $U_0=U(0)$ and $U_1=U(1/2)$,
\begin{equation}\label{eq:dist}
\big\|(U_0-U_1)\bm\alpha\big\|^2=(2-\sqrt2)E\equiv dE,\qquad d=2-\sqrt2.
\end{equation}
This is independent of the input amplitude allocation, since $(U_0-U_1)^\dagger(U_0-U_1)=dI$. Symmetric power transmission $\eta$ gives coherent-output amplitude overlap
\begin{equation}\label{eq:overlap}
z(E,\eta)=\left|\langle\bm\beta_0|\bm\beta_1\rangle\right|=\exp[-d\eta E/2].
\end{equation}
For equally likely bits, optimal \emph{single-use} Helstrom discrimination \cite{helstrom} has success
\begin{equation}\label{eq:helstrom}
P_{\mathrm{coh,Hel}}(E,\eta)=\tfrac12\bigl[1+\sqrt{1-z^2}\bigr].
\end{equation}
At $E=2,\eta=1$, this gives $P_{\mathrm{coh,Hel}}\simeq0.9154$, versus $1$ for the ideal Fock/count probe. The comparison is against coherent probes, not arbitrary nonclassical probes or classical digital channels.

With asymptotically optimal coding and collective measurements, Holevo information \cite{holevo} is the appropriate upper bound. For the binary \emph{pure coherent-state ensemble} with the optimum uniform bit distribution,
\begin{equation}\label{eq:holevo}
\chi_{\mathrm{coh}}(E,\eta,0)=H_2\left(\frac{1+z(E,\eta)}2\right).
\end{equation}
At $E=2,\eta=1$, $\chi_{\rm coh}=0.763198$ bit/use, while the two-photon device gives $1$ bit/use. For the loss-only scenario, comparing the achieved Fock rate with this coherent-ensemble Holevo upper bound is meaningful. Extending the bound to \emph{every} randomized classical optical strategy with a merely average-energy budget needs the corresponding convexity/concavity argument and careful accounting of preparation side information; we do not assert such an unrestricted theorem here.

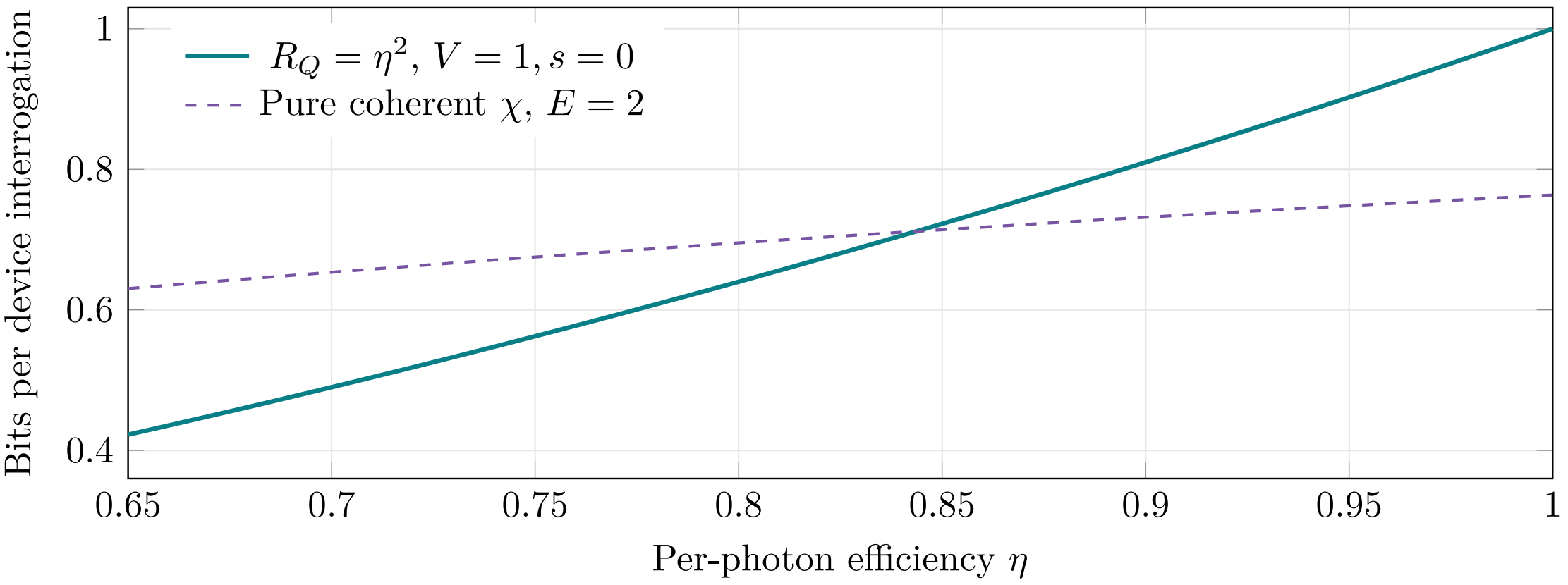
\begin{figure}[!htbp]\centering
\begin{tikzpicture}\begin{axis}[width=.90\linewidth,height=6cm,xlabel={Per-photon efficiency $\eta$},ylabel={Bits per device interrogation},xmin=.65,xmax=1,ymin=.36,ymax=1.03,grid=major,legend pos=north west,legend style={font=\small},samples=120]
\addplot[teal,very thick,domain=.65:1]{x^2};\addlegendentry{$R_Q=\eta^2$, $V=1,s=0$}
\addplot[violet,thick,dashed,domain=.65:1]{-( (1+exp(-(2-sqrt(2))*x))/2 *ln((1+exp(-(2-sqrt(2))*x))/2)/ln(2)+(1-exp(-(2-sqrt(2))*x))/2 *ln((1-exp(-(2-sqrt(2))*x))/2)/ln(2))};\addlegendentry{Pure coherent $\chi$, $E=2$}
\end{axis}\end{tikzpicture}
\caption{Loss-only comparison: an achievable Fock/count rate versus a coherent-state Holevo quantity. The plotted crossing is not an overall optical-power or device-level superiority guarantee.}
\label{fig:cap}
\end{figure}

Assume each output photon independently survives with probability $\eta$, equal for both outputs and independent of Bob's setting. Under number-resolving detection, Alice declares an erasure $\perp$ whenever fewer than two photons are detected:
\begin{equation}\label{eq:erase}
\hat b=\begin{cases}0,&(m_1,m_2)=(1,1),\\1,&(m_1,m_2)\in\{(2,0),(0,2)\},\\\perp,&m_1+m_2<2.\end{cases}
\end{equation}
For $V=1$ and perfect switching, the output is precisely a binary erasure channel with survival probability $\eta^2$, hence $R_Q=\eta^2$ bits/use. With imperfect $V$ but no other noise, erasure is independent of $b$, so
\begin{equation}\label{eq:Rloss}
R_Q(V,\eta)=\eta^2 C(V).
\end{equation}
This equality holds for the \emph{specified measurement and symmetric independent losses}; it is not a general optical-channel capacity theorem.

\textbf{Detector simplification.} Without losses, two threshold (click/no-click) detectors suffice: two clicks imply the split pattern and one click a bunched pattern. With losses, one click conflates a bunched output with missing photons. Thus PNR or multiplexed number discrimination is required if loss-related erasures must be reliably flagged. Dark events can also mimic full two-photon counts and invalidate literal ``error-free accepted bits.''

Let $s$ denote an \emph{independent discrete inversion} of Bob's selected configuration, not a small continuous perturbation of $T$. Put $p=(1+V)/2$. The actual grouped-output probabilities given Bob's intended bit become
\begin{equation}\label{eq:switchq}
q_0=sp,\qquad q_1=(1-s)p.
\end{equation}
For the counting receiver, independent erasures yield the achievable rate
\begin{equation}\label{eq:Rs}
\begin{aligned}
R_Q(V,\eta,s)=\eta^2\max_{0\le u\le1}\Big\{&
H_2\bigl((1-u)sp+u(1-s)p\bigr)\\
&-(1-u)H_2(sp)-uH_2\bigl((1-s)p\bigr)\Big\}.
\end{aligned}
\end{equation}
For $V=1$ the non-erased optical channel is a binary symmetric channel, giving the compact exact formula
\begin{equation}\label{eq:Rs1} R_Q(1,\eta,s)=\eta^2[1-H_2(s)].\end{equation}
The symmetry $R_Q(s)=R_Q(1-s)$ is a useful code-level consistency check: fully inverted switching merely relabels Bob's two symbols.

For a \emph{fixed pure coherent input} with energy $E$, after the same switching error, the conditional output states are the mixed states
\begin{align}
\rho_0&=(1-s)\ket{\bm\beta_0}\!\bra{\bm\beta_0}+s\ket{\bm\beta_1}\!\bra{\bm\beta_1},\\
\rho_1&=s\ket{\bm\beta_0}\!\bra{\bm\beta_0}+(1-s)\ket{\bm\beta_1}\!\bra{\bm\beta_1}.
\end{align}
At uniform bit prior their Holevo information is
\begin{equation}\label{eq:chis}
\begin{aligned}
\chi_{\rm coh}(E,\eta,s)
&=H_2\!\left(\frac{1+z}{2}\right)\\
&\quad-H_2\!\left(\frac{1+\sqrt{1-4s(1-s)(1-z^2)}}{2}\right),\\
z&=\exp(-d\eta E/2).
\end{aligned}
\end{equation}
This is a benchmark for a fixed-energy coherent ensemble, with arbitrary collective receiver measurements; \emph{not} a proved optimum over every randomized positive-$P$ optical transmitter subject only to an average-energy constraint.

\begin{table}[!htbp]\centering\small
\caption{One representative matched-switch benchmark ($V=0.98$, $\eta=0.90$, $E=2$, no dark counts). The Fock column is achievable; the coherent column is a Holevo bound for the specified coherent ensemble.}\label{tab:s}
\begin{tabular}{@{}rrrc@{}}\toprule
Switching error $s$ & $R_Q$ (bits/use) & $\chi_{\rm coh}$ (bits/use) & Difference\\\midrule
$0\%$ & 0.777416 & 0.731571 & $+0.045845$\\
$0.5\%$ & 0.746429 & 0.700008 & $+0.046421$\\
$1\%$ & 0.720513 & 0.675050 & $+0.045079$\\
$2\%$ & 0.674843 & 0.631871 & $+0.042972$\\
\bottomrule\end{tabular}
\end{table}
\emph{Interpretation.} A positive difference is an operational separation between an achievable Fock/count rate and the particular coherent ensemble's information bound. In the presence of stochastic switching it should not be advertised as a universal positive-$P$ capacity separation until the benchmark is globally optimized.

Let $n_i$ be the ideal output occupation (total $n_1+n_2=2$), and let $k_i$ survive independent Bernoulli thinning with efficiency $\eta_i$; let $d_i$ be independent Poisson dark events of mean $\lambda_i$. Alice observes $m_i=k_i+d_i$. The conditional count kernel is
\begin{equation}\label{eq:kernel}
K_i(m\mid n)=\sum_{k=0}^{\min(m,n)}\binom nk\eta_i^k(1-\eta_i)^{n-k}\ee^{-\lambda_i}\frac{\lambda_i^{m-k}}{(m-k)!}.
\end{equation}
The actual transition law, including stochastic switch inversion, is
\begin{equation}\label{eq:full}
\begin{aligned}
P(m_1,m_2\mid b)
&=\sum_{b'=0}^{1} S_s(b'\mid b)
\sum_{\bm n\in\mathcal N_2}P(\bm n\mid T_{b'},V)\\
&\qquad\times\prod_{i=1}^2K_i(m_i\mid n_i),
\quad \mathcal N_2=\{(1,1),(2,0),(0,2)\}.
\end{aligned}
\end{equation}
where $S_s(b'\mid b)=(1-s)$ if $b'=b$ and $s$ otherwise. The corresponding \emph{classical count-channel} capacity is
\begin{equation}\label{eq:fullcap}
C_{\rm count}=\max_{0\le u\le1}I\bigl(B;(M_1,M_2)\bigr),
\end{equation}
with $P(B=1)=u$. Equation \eqref{eq:full} accommodates unequal detector efficiencies, configuration-dependent losses (replacing $\eta_i$ by $\eta_{i,b'}$), switch errors and dark counts. If $\eta_{i,b'}$ depends on Bob's setting, erasures themselves may carry bit information and the simple factorization \eqref{eq:Rloss} must not be used.

Write $g$ for independently heralded pair availability in a clock cycle. If unavailable cycles produce a public/known erasure and Bob's bit is not otherwise leaked, the achievable per-clock rate is
\begin{equation}\label{eq:clock}R_{\rm clock}=gR_Q.\end{equation}
A fair mean-photon comparison must identify what happens in cycles where no pair is created. If the probe actually reaches $X$ only in successful cycles, its mean incident energy per clock is $E_Q=2g$ photons; a coherent transmitter compared at equal incident mean energy per cycle can use $E_{\rm coh}=2g$. This equality does \emph{not} equalize wall-plug power, electrical switching energy, discarded pump pulses, cryogenic cooling, heralding hardware or clock-time constraints.

\textbf{Example 4 (loss, switching, readiness).} For $V=0.98$, $\eta=0.90$, $s=0.005$, no dark counts, equation \eqref{eq:Rs} gives $R_Q=0.746429$ bits/use. Equation \eqref{eq:chis} for a fixed coherent probe at $E=2$ gives $\chi_{\rm coh}=0.700008$ bits/use. If $g=0.90$, then the Fock per-cycle rate is $0.671786$ and the coherent benchmark with $E=1.8$ is approximately $0.6692$ bits/cycle. The intersection under these assumptions is $g\simeq0.89382$. This threshold is conditional on the specified source readiness model and cannot stand in for a full power-budget comparison.

For the same $V,s$, setting $g=1$ and solving $R_Q(V,\eta,s)=\chi_{\rm coh}(2,\eta,s)$ yields $\eta\simeq0.86419$. This is a crossing with the \emph{specified} coherent ensemble benchmark; the number is not a hardware-independent threshold for quantum advantage.

\section{Remote optical implementation}\label{sec:remote}
The logical coupler representation in Fig.~\ref{fig:setup} need not mean that Bob's hardware is colocated with Alice. A remote embodiment uses two outbound waveguides carrying the independent photons to Bob's module and two return waveguides carrying both optical outputs back to Alice. These four directed routes may be realized in two physical fibres with bidirectional circulation or in four dedicated paths, provided circulators or routing devices separate launch and detection. Bob's device is interrogated \emph{once}, even though each photon experiences forward and backward propagation. This is the operational sense of ``single round'' used throughout the manuscript.

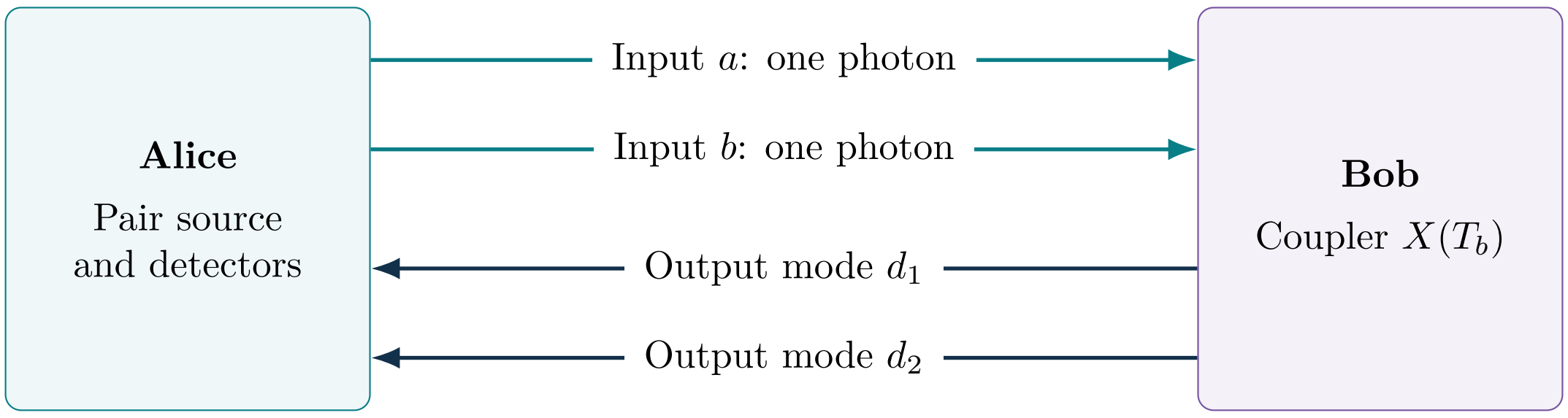
\begin{figure}[!htbp]\centering
\begin{tikzpicture}[>=Latex,font=\small,
 station/.style={draw,rounded corners,align=center,minimum height=3.65cm,minimum width=3.3cm},
 mode/.style={midway,fill=white,inner xsep=5pt,inner ysep=2pt,text=black}]
\node[station,draw=teal,fill=teal!6] (a) at (0,0) {\textbf{Alice}\\[4pt]Pair source\\and detectors};
\node[station,draw=violet,fill=violet!8] (b) at (10.8,0) {\textbf{Bob}\\[4pt]Coupler $X(T_b)$};
\foreach \offset/\name in {1.35/a,.54/b}{
 \draw[->,teal,line width=1pt] ([yshift=\offset cm]a.east) -- node[mode]{Input $\name$: one photon} ([yshift=\offset cm]b.west);}
\foreach \offset/\idx in {-.54/1,-1.35/2}{
 \draw[->,navy,line width=1pt] ([yshift=\offset cm]b.west) -- node[mode]{Output mode $d_{\idx}$} ([yshift=\offset cm]a.east);}
\end{tikzpicture}
\caption{Alice launches one photon in each input mode and receives both output modes. Bob selects the transmissivity $T_b$. Each symbol requires one interaction with his coupler. The four arrows identify directed modes and can be implemented using dedicated or bidirectional fibres.}
\label{fig:remote}
\end{figure}

Let the lossless input- and output-routing operators be diagonal phase transformations
\begin{equation}
D_{\rm in}=\mathrm{diag}(e^{i\phi_1},e^{i\phi_2}),\qquad
D_{\rm out}=\mathrm{diag}(e^{i\theta_1},e^{i\theta_2}).
\label{eq:phases}
\end{equation}
The total single-photon transformation is
\begin{equation}
U_{\rm full}(b)=D_{\rm out}U(T_b)D_{\rm in}.
\label{eq:fullremote}
\end{equation}
For an input containing one photon per distinct mode, $D_{\rm in}\ket{1,1}=e^{i(\phi_1+\phi_2)}\ket{1,1}$. At the output, $D_{\rm out}\ket{n_1,n_2}=e^{i(n_1\theta_1+n_2\theta_2)}\ket{n_1,n_2}$. Consequently,
\begin{equation}
\boxed{P(n_1,n_2\mid b;D_{\rm in},D_{\rm out})
=P(n_1,n_2\mid T_b)}.
\label{eq:phaseinvariance}
\end{equation}
\textbf{Proposition (phase-only routing invariance).} With a fixed two-photon Fock input, lossless diagonal routing and photon-number measurements, the channel transition probabilities do not depend on arbitrary relative phases accumulated in the two return paths. This does \emph{not} permit arbitrary temporal or spectral mismatches: both photons must still meet at $X$ with sufficient mode overlap to achieve the required $V$.

If the return network additionally mixes the two output modes through a non-diagonal $W$, the receiver instead observes $W U(T_b)\ket{1,1}$. Unitarity of $W$ preserves orthogonality of the two \emph{quantum states}, but the simple photon-counting decision can fail unless $W$ is characterized, compensated, or incorporated into the receiver design. The absence of a Mach--Zehnder phase lock is therefore not an assertion of immunity to modal cross-talk.

For a symmetric one-way fibre length $L$ (km) and power attenuation $\alpha$ (dB/km), the round-trip power transmission of each spatial channel is
\begin{equation}
\tau_{\rm rt}(L)=10^{-2\alpha L/10}.
\label{eq:roundtrans}
\end{equation}
Let $\eta_d$ denote detection and return-interface efficiency and $\xi$ the input preparation/coupling survival factor per photon, if both routes may be modelled by independent equivalent attenuation. The survival probability per incident photon is
\begin{equation}
\eta(L)=\xi\eta_d\,10^{-2\alpha L/10},
\qquad P_{\rm complete}(L)=\eta(L)^2.
\label{eq:etaL}
\end{equation}
For symmetrical pure losses, conditioning on two detected photons retains the exact ideal decision law. Thus a conservative rate based solely on accepted two-photon records is
\begin{equation}
\boxed{R_{Q,\rm rt}(V,s,L)=g\,[\xi\eta_d]^2\,10^{-4\alpha L/10}\,C(V,s),}
\label{eq:rrate}
\end{equation}
where $g$ describes the preparation-ready fraction per clock cycle. This formula is a specified \emph{achievable rate} and not generally the full capacity of the physical channel: partially transmitted events can carry extra information in asymmetric or mode-dependent loss models.

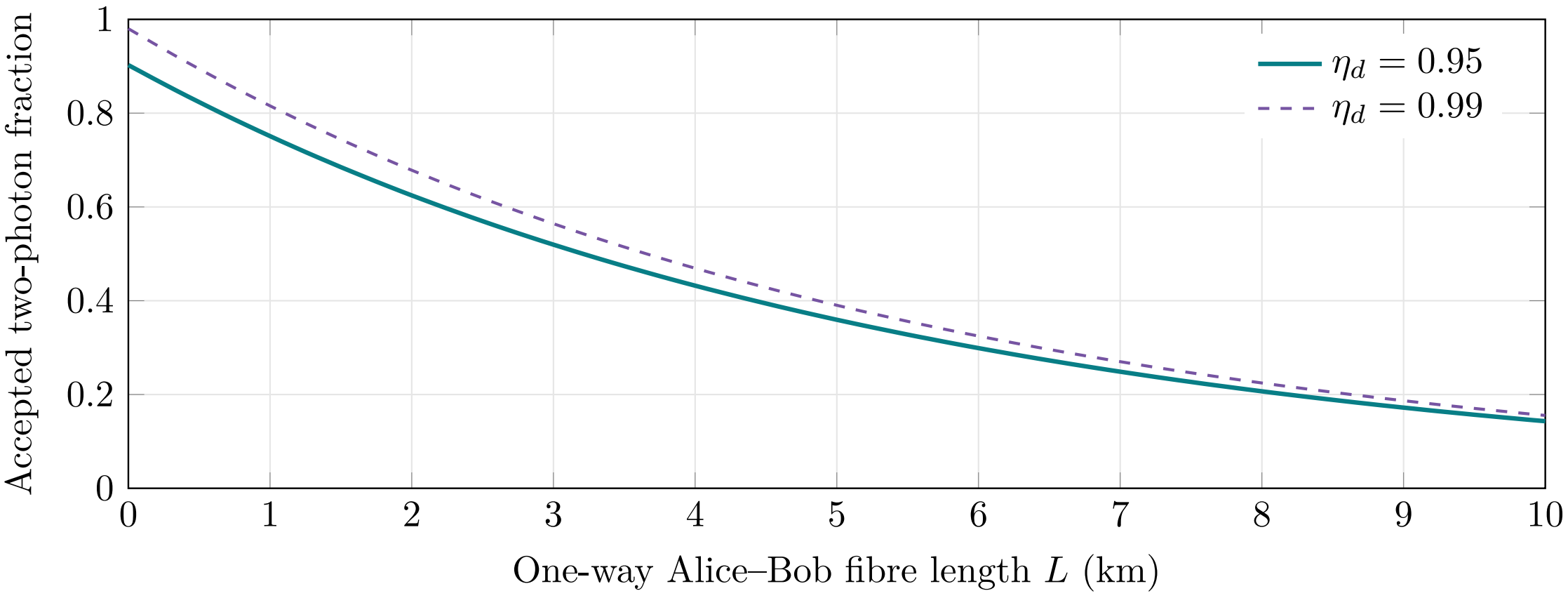
\begin{figure}[!htbp]\centering
\begin{tikzpicture}
\begin{axis}[width=.90\linewidth,height=6cm,xlabel={One-way Alice--Bob fibre length $L$ (km)},ylabel={Accepted two-photon fraction},xmin=0,xmax=10,ymin=0,ymax=1,grid=major,legend pos=north east,samples=121]
\addplot[teal,very thick,domain=0:10]{(.95*10^(-.04*x))^2};\addlegendentry{$\eta_d=0.95$}
\addplot[violet,thick,dashed,domain=0:10]{(.99*10^(-.04*x))^2};\addlegendentry{$\eta_d=0.99$}
\end{axis}\end{tikzpicture}
\caption{Illustration for $\alpha=0.20$ dB/km, $\xi=g=1$, and symmetric two-way routing. The ordinate is the complete-pair probability, not single-photon transmission.}
\label{fig:range}
\end{figure}

\textbf{Example 5 (a short remote span).} Choose $\alpha=0.20$ dB/km, $L=2$ km, $\xi=1$ and $\eta_d=0.95$. Each photon crosses 4 km of fibre, hence $\tau_{\rm rt}=10^{-0.08}\simeq0.8318$ and $\eta(L)\simeq0.7902$. The pair-survival factor is only $\eta(L)^2\simeq0.6244$. For ideal $V=1$ and $s=0$, this yields at most $0.6244$ accepted information bits per clock when $g=1$. This is below the colocated benchmark crossing in Section~\ref{sec:discussion}; it \emph{does not} by itself prove a classical coherent transmitter will attain a higher practical rate over the same span.

The simple formula \eqref{eq:etaL} assumes identical attenuation through both arms and neglects polarization-mode dispersion, spectral filtering, back-reflections, crosstalk, and unequal coupler insertion loss. In a real test these must be calibrated and incorporated in Eq.~\eqref{eq:full}, potentially with separate forward and backward mode-transfer operators. Critically, the optics must deliver the two input wave packets to $X$ within their mutual coherence time; merely routing both photons to Bob is insufficient.

\section{Related work and resource accounting}\label{sec:relation}
The remote configuration in Fig.~\ref{fig:remote} is related to plug-and-play and deterministic two-way optical communication \cite{muller,lm05}, as well as semiquantum protocols that restrict the operations of one participant \cite{boyer,boyergelles}. The closer architectural precedents are passive-user Loop-Back QKD \cite{lb,rot}, in which preparation and measurement are centralized. Here optical passivity means that the remote user does not generate or detect signal photons; it does not imply zero electrical power or the classical-operation restrictions used in semiquantum security models. The single-user link serves classical communication, not secret-key distribution.

Quantum reading provides the closest physical antecedent: discrimination of beam-splitter channels using number-diagonal probes \cite{nair}, unitary optical-device discrimination \cite{dallarno,unitary}, and experimental photon-counting readout \cite{ortolano}. The unitary experiments already establish the feasibility of extracting device information from two-output interference. In contrast with an optical memory, the coupler here is a user-controlled transmitter of symbols. Unlike general adaptive reading capacity \cite{daswilde,pirandolalimits}, our rate is the classical capacity of a specified preparation and receiver, including the erasure and noise model. The comparison with coherent probes is therefore a matched benchmark, not an optimization over all classical or quantum strategies.

The two-user extension is closer in functionality to quantum private comparison than to single-user reading. Rotational-encryption comparison \cite{hou} encodes private data on separately transmitted photons; semiquantum comparison with Bell states \cite{sqpc} uses a different allocation of operations and trust. Here the same pair traverses both devices, and the mediator removes a fresh preparation label from the final binary optical label. This realizes the algebra of a binary additive mask, analogous to the perfect-secrecy principle of Shannon \cite{secrecy}, for the restricted intermediate view. The analogy does not extend to joint observations of the preparation and intermediate field, which can expose a user's bit. Nor does disclosure of parity alone certify honest execution or protect against malicious inputs. For binary inputs equality is equivalent to zero parity; for longer strings, revealing every bitwise parity can disclose more than a single equality flag. Consequently, the present result should be understood as mediated binary agreement with view-specific privacy, not as a replacement for general quantum private comparison.

\begin{table}[!htbp]\centering\small
\caption{Architectural comparison. A shared infrastructure philosophy does not imply equivalence of security goals or physical observables.}\label{tab:architectures}
\begin{tabularx}{\linewidth}{@{}p{.22\linewidth}*{3}{>{\raggedright\arraybackslash}X}@{}}\toprule
Property & Loop-Back QKD & Sagnac interferometry & RFR-X (present)\\\midrule
Remote action & Polarization/basis rotation & Phase or relative delay & Spatial-mode transmissivity $T$\\
Carrier and route & Forward-and-return quantum carrier & Counterpropagating components in one closed loop & Two simultaneous photons, separate input/output modes\\
Alice's readout & Polarization or Bell-state observable (variant dependent) & Intensity/phase response & Photon-number output occupation\\
HOM required & No, not intrinsically & No, not intrinsically & Yes, for deterministic split/bunch contrast\\
Security claim & Requires a QKD security analysis & Not automatic & No QKD security claim\\
Optical source at remote node & Not required & Not intrinsically required & Not required\\\bottomrule
\end{tabularx}
\end{table}

A Sagnac interferometer \cite{sagnac} creates two counterpropagating components of a field in a common closed circuit and compares the relative phase accumulated along the loop. In the single-user link the relevant interference is a \emph{two-photon amplitude cancellation inside a single two-port coupler} with one photon in each input. Neither a closed counterpropagating loop nor an externally phase-modulated arm is required by the logical protocol. A Mach--Zehnder circuit may be used internally to implement a variable coupler; that is an engineering realization, not an additional protocol-level interference stage. Crucially, a physical Alice--Bob--Alice propagation path does not by itself turn the apparatus into Sagnac.

In polarization Loop-Back variants, Alice's observable data encode compositions of remote rotations, schematically $\mathcal B_{N}\circ\cdots\circ\mathcal B_1$, and security is evaluated under the corresponding preparation, sifting and adversarial model. Here the analogous operation is a reconfigurable scattering transformation, $U(T_b)$, acting in a two-mode bosonic Fock space; the relevant observable is two-photon output occupation. The shared architecture supplies an important experimental motivation for remote low-complexity nodes but does not transfer QKD secrecy, sifting efficiency, or composable security to this communication model.

\begin{table}[!htbp]\centering\small
\caption{Role of established research and the system-level scope investigated here.}\label{tab:prior}
\begin{tabularx}{\linewidth}{@{}p{.25\linewidth}*{2}{>{\raggedright\arraybackslash}X}@{}}\toprule
Topic & Established physical or theoretical result & Present specialization\\\midrule
HOM interference \cite{hong,bouchard} & Two-photon interference at a balanced splitter & Bit-controlled split/bunch receiver alphabet\\
Single-use quantum device discrimination \cite{dallarno,unitary} & Optimal energy/error methods for passive devices & Explicit communication channel and count decoder\\
Number-state optical reading \cite{nair} & Nonclassical performance of number-diagonal probes & Remote controlled two-mode setting and losses\\
Experimental quantum reading \cite{ortolano} & Laboratory interrogation of optical encodings & One-round forward/return performance targets\\
Private comparison \cite{hou,sqpc} & Mediated equality under specified trust & Sequential couplers and restricted-view parity privacy\\
Loop-Back QKD \cite{lb,rot} & Centralized preparation/measurement; lightweight user operations & Modulation in spatial coupler and ordinary classical data link\\\bottomrule
\end{tabularx}
\end{table}

For $N_{\rm pairs}$ launched pairs, the launched optical energy is $2N_{\rm pairs}\hbar\omega$. If the forward transmission is symmetric with per-photon survival $\tau_f$, the expected energy incident on the remote coupler is $2N_{\rm pairs}\tau_f\hbar\omega$. It excludes successful-pair yield, pumping energy, heralding, stabilization, cryogenic detection, electro-optic driver losses and switching overhead. A meaningful implementation comparison must distinguish
\begin{equation}
\begin{aligned}
\mathcal E_{\rm launch}&=\frac{R_{\rm clock}}{2g\hbar\omega},\qquad
\mathcal E_{\rm incident}=\frac{R_{\rm clock}}{2g\tau_f\hbar\omega},\\
\mathcal E_{\rm wall}&=\frac{f_{\rm clock}R_{\rm clock}}{P_{\rm total}}.
\end{aligned}
\end{equation}
Here $g>0$ is the pair-launch probability, $\tau_f>0$ is the forward transmission to the coupler, $R_{\rm clock}$ is the achieved information in bits per clock cycle (including erasures and unavailable pairs), and $f_{\rm clock}$ is the clock frequency in Hz. In the remote example $R_{\rm clock}=R_{Q,\rm rt}$. The total average electrical power $P_{\rm total}$ includes the pump, source, drivers, detectors and control, without double counting. All three efficiencies have units of bits per joule, but their denominators represent different resource boundaries. The incident-energy metric is not a system-wide efficiency measure, and a fair coherent benchmark must use the same boundary and clock budget. These quantities need not have the same ranking across technologies.

Bob's modulator is an optically interrogable object. In an adversarial environment a third party may probe $X$ with unauthorized light, monitor returning fields, or exploit side channels. The single-user readout is a communication channel. For two users, the privacy statement in Section~\ref{sec:two} concerns the specified ideal views and assumes an authenticated announcement. This distinction is central when relating the architecture to existing Loop-Back security literature. Any cryptographic application would require an additional threat model and independent proof, including optical injection and Trojan-horse exposure \cite{trojan}.

\section{Experimental validation}

Recent studies of imperfect-source HOM interference \cite{imperfect} and high-efficiency photon-number-resolving receivers \cite{pnr} motivate separate calibration of the source and receiver. Characterize the two prepared photons using calibrated HOM dips at $T=1/2$. Independently determine $T_0,T_1$ by classical power measurements, then estimate $P(n_1,n_2\mid b)$ under the actual two-photon probe. Fit the three allowed two-photon occupations with the ideal law in Eq.~\eqref{eq:q} and measure residual events outside the nominal total photon number.

With the remote element installed, measure the launch and return efficiencies of both modes, their differential group delay, polarization mismatch, residual coherent cross-talk and mode visibility at the coupler. A full return-path transfer matrix measurement can determine whether the received photon-number measurement remains aligned with the ideal output basis or requires compensation. Verify the path-phase invariance predicted by Eq.~\eqref{eq:phaseinvariance} while deliberately sweeping the differential return phase, and separately introduce temporal delay to measure the reduction in $V$.

For each symbol, Bob selects one of the two transmissivities once; Alice emits one prepared pair and records both outputs. Estimate bit-conditioned histograms, single-symbol BER, erasure rate and mutual information, with confidence intervals from independent repeated symbols. A matched coherent benchmark should use identical timing, modulator configuration, input/output access, fibre span, effective optical energy and measurement options. Error correction may be used to study long-message rates but must not be mistaken for multiple optical interrogations per symbol.

The model yields the experimentally falsifiable predictions: (i) in the lossless ideal regime, the split probability vanishes at $T=1/2$; (ii) for a diagonal return network, sweeping arbitrary return-only phases leaves the full photon-count distribution unchanged; (iii) the accepted pair fraction decreases quadratically in per-photon return efficiency; and (iv) introducing calibrated modal mixing changes simple photon-count discrimination even when state distinguishability is in principle preserved by unitary propagation. For the two-user realization, Fig.~\ref{fig:two-phase} gives a separate eight-triple test that isolates inter-user phase drift.

\section{Discussion}\label{sec:discussion}

The proposed arrangement implements communication by interrogation of a user-configurable, optically passive two-port element. Bob's symbol is represented by the device setting, whereas Alice supplies the interrogating photons, the phase-stable mode preparation and the final measurement. This distribution of physical resources is relevant to remotely controlled optical tags and low-optical-power terminals: the modulating user does not require a source of signal photons. In the ideal single-use regime, the transmissivities $T_0=0$ and $T_1=1/2$ map onto orthogonal two-photon output states, permitting a deterministic receiver decision with an elementary photon-counting rule.

The information-theoretic formulation characterizes the device as a binary-input channel rather than only as a state-discrimination experiment. In particular, the asymmetric transition law in Eq.~\eqref{eq:matrix}, the capacity in Eq.~\eqref{eq:capacity}, and the full noisy-count kernel in Eq.~\eqref{eq:full} provide distinct performance measures for individual symbols and coded transmissions. The analytical dependence on $T(1-T)$ further identifies how the choice and calibration of device settings affect the robustness of the link.

The comparison in Section~\ref{sec:relation} situates the optical mechanism within established unitary discrimination and the mediated protocol within private comparison. The distinctive system-level question is whether one centralized pair source and receiver can support both remote symbol readout and sequential parity extraction without requiring a signal source or detector at either user. The derived rates and phase-error model specify experimentally testable conditions for this architecture, rather than a claim of priority for the underlying interference or a universal security advantage.

The achievable photon-count rate is particularly simple for independent, symmetric loss and number-resolved detection: $R_Q=\eta^2 C(V,s)$ when dark counts are negligible. Unlike a generic bit-error approximation, this factorization treats a missing photon as an identifiable erasure. The same simplification fails if the loss depends on the selected configuration or if dark events imitate complete two-photon detections. Accordingly, the full conditional-count model is appropriate for experimental parameter estimation.

For the representative operating point $V=0.98$, $\eta=0.90$ and $s=0.005$, the calculated rate $R_Q=0.746429$ bits per interrogation exceeds the $0.700008$-bit Holevo information of the designated fixed-energy coherent ensemble. This quantitative comparison provides a useful system benchmark; it is distinct from a globally optimized bound over every positive-$P$ optical preparation under switching uncertainty. The availability factor $g$ and the full electrical and optical resource budget must also be considered when assessing wall-clock throughput or device-level energy efficiency.

The remote loop-back implementation adds a concrete, testable physical boundary to the otherwise colocated discrimination model. Diagonal return phases do not affect photon counts, whereas coupling loss, temporal distinguishability and intermodal mixing can reduce practical performance. The resulting round-trip rate in Eq.~\eqref{eq:rrate} connects the information-theoretic model to measurable fibre parameters and motivates experimental demonstrations over short spans before comparing with conventional passive optical tags.

A practical evaluation can directly test the predicted transition kernel by recording $(m_1,m_2)$ histograms under both device settings, characterizing the HOM visibility, independently measuring the switching error and actual transmissivities, and calibrating the photon-number discrimination and dark-count statistics. Comparisons with coherent-state interrogation should use the same modulator, optical path, clock budget, access to output modes and incident-energy convention. Such a measurement program would establish the practical operating region of the proposed communication architecture and determine whether its energy--information advantages translate into a useful experimental margin.

\section{Conclusions}
A centralized optical infrastructure can retrieve a remote user's bit through a configurable passive coupler, with deterministic split/bunch readout in the ideal two-photon regime. The counting-channel model quantifies the effects of distinguishability, switching, loss and source readiness, and identifies a performance separation from a specified coherent ensemble without asserting a universal classical bound. In the two-user extension, a fresh private preparation label enables public parity recovery and masks the intermediate field under the stated ideal observation model; joint access to launch and intermediate fields defeats this protection.

The architecture is relevant to lightweight optical terminals and mediated agreement networks. Experimental work should test the conditional count distributions, round-trip losses and inter-user phase sensitivity, and compare optical and electrical energy budgets against matched coherent probes. An extension to programmed coupler sequences for exact multiuser unanimity, motivated by ordered-angle coding \cite{ordered}, remains open: the fixed settings analyzed here do not distinguish unanimity from all other even-parity configurations for four users. Broader cryptographic guarantees require a separate adversarial analysis.

\appendix
\section{Asymmetric channel capacity}
For $p=(1+V)/2$, the single-use binary count channel has $W(1\mid0)=0$ and $W(1\mid1)=p$. If $u=P(B=1)$, the marginal probability of output $1$ is $up$ and
\begin{equation}
I(u)=H_2(up)-uH_2(p).
\end{equation}
Differentiation gives $I'(u)=p\log_2[(1-up)/(up)]-H_2(p)$. The stationary point is
\begin{equation}
up=\frac{1}{1+2^{H_2(p)/p}},\quad
u^*=\frac{1}{p[1+2^{H_2(p)/p}]}.
\end{equation}
For $p\in[1/2,1]$, this value is feasible and $I''(u)<0$. Substitution produces Eq.~\eqref{eq:capacity}. This derivation fixes the distinction between a finite-shot hard decision and the asymptotic coded rate.

\section{Single-photon discrimination}
The relative single-particle unitary $U(0)^\dagger U(1/2)$ has eigenvalues $e^{\pm i\pi/4}$ up to an irrelevant common phase. For any input one-photon state, its expectation lies in the segment joining these two points, hence the minimum possible overlap modulus is $1/\sqrt2$. Helstrom discrimination \cite{helstrom} for equally likely pure states then obeys
\begin{equation}
P_{\rm succ}^{(1)}\le \frac12\left(1+\sqrt{1-\frac12}\right)
=\frac12\left(1+\frac1{\sqrt2}\right)\approx0.85355.
\end{equation}
A suitable one-photon input saturates this bound. In contrast, the chosen two-photon probe yields zero output-state overlap in a single device use. This verifies the minimality of two photons \emph{among fixed photon-number sectors $N\le2$ for the two specified unitaries}; it is not a global optimum theorem for arbitrary indefinite-number states and unconstrained ancillas.

\section{Numerical verification}
The ancillary script \texttt{verify.py} implements the closed-form $H_2$, the one-dimensional optimization in \eqref{eq:Rs} and the coherent-ensemble bound in \eqref{eq:chis}. A direct implementation of \eqref{eq:kernel} and \eqref{eq:full} can compare predicted detector histograms with experimental data. Representative evaluations and root-finding values are generated by executing \texttt{python verify.py}.

The script \texttt{verify\_cascade.py} propagates the normalized two-photon basis through the composed mode transformation, checks both preparations and all four user settings over a phase sweep, the conditional intermediate states, and the public-parity bias, and verifies the alternative-source example.

\end{document}